\documentclass[11pt]{article}
\usepackage[margin=1in]{geometry}
\usepackage{amsmath,amssymb,amsthm}
\usepackage{booktabs}
\usepackage{pifont}          
\usepackage{graphicx}
\usepackage{hyperref}
\makeatletter
\g@addto@macro\ttfamily{\hyphenchar\font=`\-\relax}
\makeatother
\let\WCorigunderscore\_
\renewcommand{\_}{\WCorigunderscore\allowbreak}
\newtheorem{lemma}{Lemma}

\title{What to Protect When You Quantize a
  Mixture of Experts\\
  \large Pricing the Router-Preservation Instinct Across Nine MoE Families}
\author{%
  Fanzhe Wei\\ Metask Lab\\ {\small\texttt{whyer1@gmail.com}}
  \and Li Liu\\ Metask Lab\\ {\small\texttt{muriel092611@gmail.com}}}
\date{}

\begin{document}
\maketitle

\begin{abstract}
Every quantized mixture-of-experts ships around one instinct: protect
the router. Production checkpoints exempt the gate from quantization;
calibration methods align quantized routing to the full-precision
reference; quantizers are ranked by flip rate. We price this instinct
with pre-registered verdicts across nine MoE families ($485$k tokens of
production-scope capture) and four models with full replay accounting
($16$B--$48$B, two gate mechanisms, two quantizers including a
from-scratch GPTQ~\cite{gptq2023} verified per-matrix). It fails
everywhere. The
certificate that would guard routing invariance binds on
$94$--$100\%$ of production traffic and stays unusable after every
sound tightening we can construct. The flips it would prevent
anti-predict damage (risk ratios $0.71$--$0.84$). And preservation
itself is mispriced in both directions: replaying full-precision
routing recovers a constant $8$--$17\%$ of quantization damage --- an
invariant we cannot move with bit depth, group size, quantizer,
perturbation scope, gate mechanism, or evaluation domain --- worth
$0.75\%$ of base perplexity at the four-bit depth production ships,
while past a model-dependent damage cliff its sign reverses and
alignment becomes harmful ($-42\%$ under GPTQ at two bits), where
retraining the gate \emph{away} from the reference recovers a third of
the loss. A per-token decomposition explains both: the net share is
the residue of two nearly cancelling flows, so consistency objectives
harm nearly half the tokens they touch at every operating point; and
an oracle choosing the better routing per token removes
$98.6$--$99.9\%$ of shipped-depth damage but only $14$--$22\%$ past
the cliff --- at the depth everyone ships, expert-quantization damage
is a per-token routing choice made wrong, not capacity lost. Each
negative carries its prescription: spend the protection budget on
uniform expert precision, report the routing-change rate, and leave
the router alone until the cliff, where the right move is adaptation,
not alignment.
\end{abstract}


\section{Introduction}
\label{sec:intro}

Every mixture-of-experts model that ships today is quantized around a
single instinct: the router is precious. Production checkpoints exclude
the gate from quantization as a matter of course; calibration methods
add loss terms to keep the quantized model's expert selection aligned
with the full-precision model's; practitioners rank quantizers by how
few routing decisions they flip. The instinct has never been priced.
This paper prices it, and the price is wrong in both directions at
once: at the precision production actually ships, everything spent
protecting routing protects a channel that carries no measurable
damage; and past the compression depth where damage becomes severe,
aligning to the full-precision router is not merely unhelpful but
harmful, and the correct move --- retraining the $0.02\%$ of parameters
the convention already keeps in full precision --- points \emph{away}
from the full-precision router, not toward it.

This is a claims-complete companion to a theory paper\footnote{Companion theory paper, \emph{Pricing the Risk of Runtime Compression: Anytime-Valid Admission and a Served-Output Law for Compressed Serving State}, by the same authors, posted concurrently. Each paper is self-contained; neither claims the other's results.} that asks what a
serving system \emph{should} certify; the two share an experimental
substrate but answer different questions, and each stands alone. Here
the question is empirical and adversarial: take the community's
protective instinct seriously, build the strongest certificate of
routing invariance we can, measure everything it presumes, and report
what survives. Almost nothing does, and each failure is specific
enough to carry an instruction. Our measurements run pre-registered
verdicts on nine MoE families from eight vendors ($485{,}138$ tokens of
production-scope capture), four models with full quality-side replay
accounting ($16$B--$48$B, two gate mechanisms including the
aux-loss-free correction-bias design production ships), two evaluation
domains, and two quantizers including a from-scratch GPTQ that passes a
per-matrix reconstruction check on all $5{,}070$ expert weights.

Three results organize everything else. First, an \emph{invariant}: the
fraction of quantization damage that preserving the full-precision
routing would recover is $8$--$17\%$, flat across every knob we can
turn --- bit depth, quantization group size, quantizer quality,
perturbation scope, gate mechanism, evaluation domain, and model
family. Second, a \emph{regime change}: past a model-dependent damage
threshold the sign reverses, and replaying the original routing hurts
--- by $42\%$ of the loss under GPTQ at two bits --- while
gate-only retraining, worthless at the shipped depth, buys back a third
of the damage. Third, a \emph{decomposition} that explains both: the
net recovery is the residue of two nearly cancelling per-token flows,
so the consistency objective the literature optimizes is, at every
operating point we measured, harming nearly half the tokens it
touches; and an oracle that merely picks, per token, the better of the
two routings eliminates $98.6$--$99.9\%$ of all quantization damage at
the shipped depth --- the damage is not lost capacity but a per-token
binary choice made wrong --- yet only $14$--$22\%$ past the cliff,
where the representations themselves are broken.

None of this required a new training method, and we propose none. The
contribution is an account: a replay instrument any lab can run, the
measurements it produces under pre-registered verdicts (including
three prospective predictions that survived contact and nine of our own
working hypotheses that did not --- we report both), and the
prescriptions the account licenses. Where our results collide with
published ones at the level of sign, we reproduce the comparison on the
same model and evaluation domain, list every protocol difference we
cannot eliminate, and state the conflict rather than adjudicate it.

\section{Setup and inherited contracts}
\label{sec:setup}
We inherit the typed-contract vocabulary of our prior systems
(WitCert~\cite{witcert2026} and its observability
companion~\cite{witprobe2026}): typed
input/output metrics with mismatch
rejection; certified / partial / empirical tiers; per-request ledgers;
and machine-checked (Lean~4) soundness for the probabilistic kernel.
Notation: a serving process emits memory/compute events $t=1,2,\dots$
with filtration $(\mathcal F_t)$; a precision plan assigns each linear
component $\ell$ an action $a_\ell$ (bit-width, exact-keep, or
fallback); request-level risk is budgeted as $\delta_{\mathrm{req}}$.
The whole paper turns on one structural requirement, which we state once
and then never relax:
\begin{equation}\label{eq:predictable}
  a_t\in\mathcal F_{t-1},
  \qquad
  L_t\in[0,1]\ \text{is}\ \mathcal F_t\text{-measurable},
  \qquad
  \mathbb{E}\big[L_t\mid\mathcal F_{t-1}\big]\le\mu .
\end{equation}
Decisions must be \emph{predictable} --- chosen before the loss they
incur is revealed --- because an anytime bound over a stream that adapts
to its own outcomes is otherwise not a bound at all.

\subsection{What is inherited and what is new}
Sound runtime certificates for KV-cache quantization exist (ours and
independent work): request-conditioned, sound, and demonstrated inside a
serving loop. We inherit that vocabulary and claim none of it. Nor do we
claim the anytime-valid budget that \emph{drives} decisions --- that is
the companion paper's contribution, and we neither restate its results
nor depend on them.

What this paper adds is not a guarantee but a price, and it is charged
twice, because the instinct it examines has two forms. One can try to
\emph{guarantee} routing invariance --- we build the strongest such
certificate we can and report what it costs to run
(\S\ref{sec:cert}). Or one can simply \emph{preserve} the routing,
with no certificate at all, as production checkpoints and consistency
losses do --- we measure what that buys (\S\ref{sec:replay}). The two
halves are independent: the second needs nothing from the first, and its
results would stand even if a usable routing certificate existed. Both
answer in the negative, for unrelated reasons, which is why we report
them separately rather than as one argument.

\section{The routing-margin certificate, built to be beaten}
\label{sec:cert}
\label{sec:router}
\begin{lemma}[strict-gap top-$k$ stability]
\label{lem:s1}
Let $z\in\mathbb R^E$ be routing logits with $k$-th margin
$m_k(z) = z_{(k)}-z_{(k+1)} > 0$. If
$\|\widehat z - z\|_\infty < m_k(z)/2$ then
$\mathrm{top}_k(\widehat z)=\mathrm{top}_k(z)$. Ties yield $m_k=0$ and
are never certified (fallback).
\end{lemma}
The lemma is elementary; its value is operational: $m_k$ is computable
from the logits the router already produced ($O(k)$ on top of top-$k$),
and $\|\widehat z-z\|_\infty$ is exactly the quantity a certified
logit-error radius bounds. The certificate never lies
(soundness is a theorem, checked mechanically in our harness:
zero violations across all measurement arms of this paper); its only cost is
refusals.

\begin{figure}[htbp]\centering
\includegraphics[width=\linewidth]{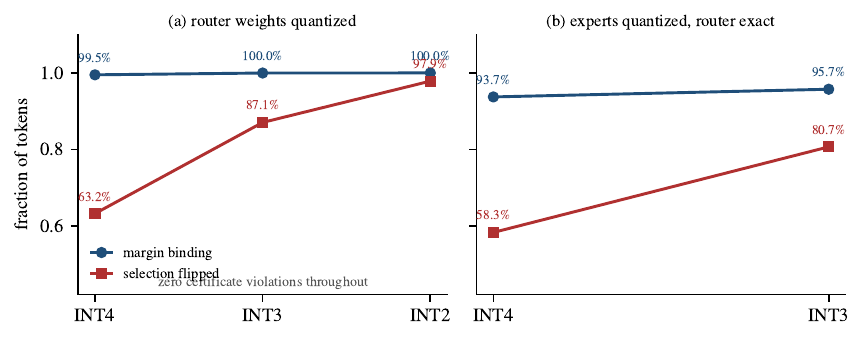}
\caption{The certificate is sound and the gate is still unusable
\emph{at this model's $k$}. Fraction of tokens whose top-$k$ margin is
binding, and fraction whose selection actually flips, as precision drops.
\textbf{(a)} quantizing the router weights themselves; \textbf{(b)}
quantizing experts while keeping the router exact. Binding stays near one
in both, so a routing-invariance gate would refuse essentially all
traffic here --- while the certificate itself records zero violations.
That combination, not a failure of soundness, is what redirects the
paper; Table~\ref{tab:crossfamily} shows how far it generalises and
where it stops.}
\label{fig:router}
\end{figure}

Figure~\ref{fig:router} plots both arms across precisions. The
certificate itself is one inequality per token,
\begin{equation}
m=s_{(k)}-s_{(k+1)}>2L\varepsilon_\infty
\;\Longrightarrow\;
\text{selected set unchanged }\forall\,
\|\Delta z\|_\infty\!\le\!\varepsilon_\infty ,
\label{eq:cert}
\end{equation}
where $s$ is the \emph{selection score} and $L$ its Lipschitz constant;
$m\le2L\varepsilon_\infty$ is the binding case, on which the gate must
refuse.

\paragraph{The same measurement on a production-scale MoE.} The arms
above run on a $64$-expert model whose selection rule is plain greedy
top-$k$. Our serving-line model is not that: DeepSeek-V4-Flash routes
$256$ experts top-$6$ under bias-corrected (``noaux-tc'') selection,
where the quantity that
decides selection is $s(z)+b$ with a per-expert bias $b$. That detail
matters more than the model size, because it invalidates the shortcut the
smaller arms rely on --- with a per-expert bias the ordering is no longer
determined by the logits, so a margin taken in the logit domain is not a
margin on anything the router does. We therefore recompute in the
\emph{selection-score} domain, certifying with $m>2L\varepsilon_\infty$
where $L$ is the Lipschitz constant of the scoring function
($L=0.319087$ for $\mathrm{sqrtsoftplus}$, the numerical maximum $0.319086343$ rounded \emph{up}, so
the certificate stays sound).

Capturing the router's own inputs on $40$ score-routed layers
($42{,}160$ tokens; the model's three hash-routed layers are excluded
because those layers assign experts from the token id and a margin
is undefined there), the answer is the same one, only sharper: at INT4
the margin binds on $99.0\%$ of tokens, and $37.7\%$ of selections
actually flip. Certificate soundness holds exactly --- zero violations at
every precision.

We then repeated the measurement across model families, holding the
quantizer and the pre-registered thresholds fixed and letting only the
routing rule vary (Table~\ref{tab:crossfamily}). Which domain the margin
must be taken in follows from the \emph{routing rule}, not from the model
name:
\begin{equation}
\text{no bias:}\;\;
\operatorname*{top\text{-}}_k s(z)=\operatorname*{top\text{-}}_k z,\;\;L=1
\qquad
\text{bias:}\;\;
\operatorname*{top\text{-}}_k\bigl[s(z)+b\bigr],\;\;L=\sup|s'| .
\label{eq:domains}
\end{equation}
The left case is exact because a monotone $s$ cannot reorder; the right
case is not, and taking the margin in the logit domain there would
certify the wrong ordering. One caliber must be stated before the
numbers are read: $\varepsilon_\infty$ here is the \emph{realized}
per-token maximum logit error, so these figures describe a certificate
that has been handed the perturbation's magnitude for free. That makes
them the \emph{optimistic} end --- a certificate that must run without
that information does strictly worse, and \S\ref{sec:conservatism}
measures how much worse. Under that discipline nine models from eight
vendors --- $8$ to $384$
experts, three scoring functions, greedy, bias-corrected and grouped
selection --- agree on soundness: zero violations, everywhere, at every
precision. They disagree on \emph{usability}, and the disagreement has a
single explanation. Binding is governed by $k$, the number of experts a
token commits to, and by almost nothing else: $99.8$--$99.9\%$ at
$k{=}8$ across five models, four vendors and three expert counts
($128$, $256$, $384$), $99.0\%$ at $k{=}6$, $93.6\%$ at $k{=}4$,
$38.9\%$ at $k{=}2$, and $35.2\%$ at $k{=}1$.

That last point matters more than the others, because it is where the
pre-registered branch changes. On Llama-4-Scout the verdict is
``alive'', not ``too small'': the gate admits two thirds of
traffic and intervenes on the rest, which is the regime an online
certificate was designed for. We treated that as a prediction rather
than an anecdote. Before measuring Mixtral-8x7B we recorded what the
$k$-law implies for it --- $k{=}2$ should land between $35.2\%$ and
$93.6\%$ and nearer the lower end --- and it does, at $38.9\%$, with the
same ``alive'' verdict. Nine models put the boundary between $k{=}2$ and
$k{=}4$, and put it there regardless of whether the model has $8$ experts
or $384$.

\begin{figure}[htbp]\centering
\includegraphics[width=\linewidth]{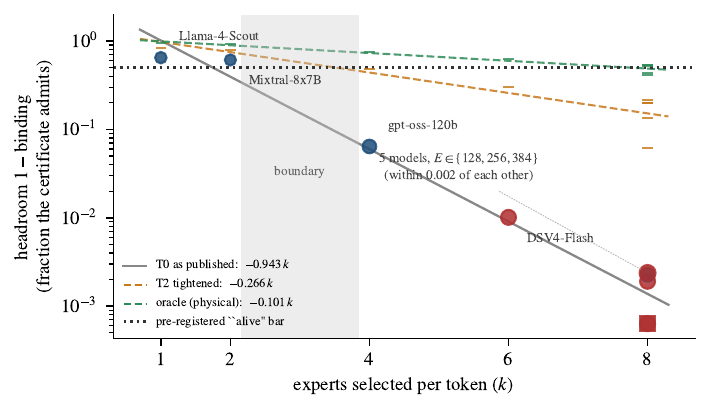}
\caption{The $k$-law, and how much of it is the instrument. Points are
certificate headroom $1-\text{binding}$ against the number of experts
each token selects, for nine models from eight vendors at INT4 under one
quantizer and one pre-registered threshold set. The vertical axis is
logarithmic, so each fit is an exponential law. Marker size encodes
expert count and carries no visible signal, which is the point; colour
marks whether routing uses a per-expert bias (which forces the margin
into the selection-score domain and costs a Lipschitz factor) and the
square marks the one two-stage grouped rule --- neither displaces a
model from its line. The three fits are the same tokens judged by
successively tighter criteria (\S\ref{sec:conservatism}): the solid line
is the certificate as published, the dashed lines are the tightened
bound and the physical quantity it approximates, with tick marks at
their per-model values. Their exponents are Eq.~(\ref{eq:slopes}). Read
together they say that the steep decay is mostly the bound degrading
with $k$, not the models: above the dotted bar the pre-registered
verdict is ``alive''. The published certificate reaches it only at
$k\le2$, whereas the physical quantity --- whether the selected set
survives at all --- sits above the bar at every $k$ through $6$ and for
three of the five $k{=}8$ models. That comparison is descriptive, not a
verdict: the pre-registered branch is defined on what a certificate
admits, and no certificate can be the oracle. The
shaded band is where the published boundary falls; no production MoE we
could obtain sits inside or to the left of it.}
\label{fig:klaw}
\end{figure}

The dependence is quantitative and simple. Regressing the log of the
certificate's headroom $1-\text{binding}$ on $k$ across all nine models
gives $\log(1-\text{binding})\approx0.95-0.943\,k$ with $R^2=0.962$:
\emph{each additional expert a token commits to costs roughly $61\%$ of
the remaining headroom}. Expert count contributes almost nothing by
comparison: at $k{=}8$, five models spanning $128$ to $384$ experts sit
within $0.002$ of each other, and the model with the \emph{most} experts
(Kimi-K2.5, $384$) has marginally \emph{more} headroom than one with a
third as many. A threefold change in expert count moves binding less than
switching vendor does. We read this as a statement about what the
certificate has to protect: one boundary per selected expert, and margins
that shrink geometrically as boundaries accumulate. It also says what
would have to change for pillar~B to become viable, and it is not a
tighter inequality: it is a routing rule that commits each token to fewer
experts. Figure~\ref{fig:klaw} shows why we call it a law rather than a
trend: on a logarithmic headroom axis the nine models fall on a line.
Written out,
\begin{equation}
1-\mathrm{binding}(k)\;\approx\;e^{0.95}\,e^{-0.943\,k}
\;=\;2.6\cdot(0.39)^{k},
\qquad R^2=0.962 ,
\label{eq:klaw}
\end{equation}
with the expert count $E$ entering nowhere: the five $k{=}8$ models span
$E\in\{128,256,384\}$ and agree to within $0.002$. We report
Eq.~(\ref{eq:klaw}) as a property of \emph{this certificate}, not of MoE
routing, and \S\ref{sec:conservatism} is why: holding the tokens and the
quantizer fixed and only tightening the bound moves the exponent from
$-0.943$ to $-0.266$, and the physical quantity --- whether the selected
set actually survives --- decays at $-0.101$. Roughly a tenth of the
observed $k$-dependence is the model; the rest is the instrument
degrading with $k$.

So the honest statement of pillar~B's
negative result is narrower and sharper than the one we could make from
the proxy alone. The routing certificate is not useless; it is unusable
\emph{for the fine-grained top-$k$ routing that current production MoEs
use}, and it becomes usable as $k$ falls. A system that routes to one
expert can gate on routing invariance. The models we serve do not.

\begin{table}[htbp]\centering\small
\setlength{\tabcolsep}{4pt}
\resizebox{\linewidth}{!}{%
\begin{tabular}{@{}llrllrrr@{}}
\toprule
Model & Selection rule & Experts/$k$ & Margin domain & $L$
& binding & flips & viol.\\
\midrule
Llama-4-Scout & softmax, greedy & $16$/$1$ & logit & $1$
 & $\mathbf{35.2\%}$ & $6.2\%$ & $0$\\
Mixtral-8x7B & softmax, greedy & $8$/$2$ & logit & $1$
 & $\mathbf{38.9\%}$ & $7.9\%$ & $0$\\
gpt-oss-120b & softmax, greedy & $128$/$4$ & logit & $1$
 & $93.6\%$ & $24.6\%$ & $0$\\
DeepSeek-V2-Lite & softmax, greedy & $64$/$6$ & logit & $1$
 & $93.7\%$ & $58.3\%$ & $0$\\
Qwen3-30B-A3B & softmax, greedy & $128$/$8$ & logit & $1$
 & $99.8\%$ & $56.7\%$ & $0$\\
DeepSeek-V4-Flash & sqrtsoftplus, bias & $256$/$6$ & selection score & $0.319$
 & $99.0\%$ & $37.7\%$ & $0$\\
MiniMax-M2.7 & sigmoid, bias & $256$/$8$ & selection score & $0.25$
 & $99.8\%$ & $46.8\%$ & $0$\\
GLM-5.2 & sigmoid, bias & $256$/$8$ & selection score & $0.25$
 & $99.9\%$ & $47.6\%$ & $0$\\
Kimi-K2.5 & sigmoid, bias & $384$/$8$ & selection score & $0.25$
 & $99.8\%$ & $46.8\%$ & $0$\\
DeepSeek-V3.2 & sigmoid, bias, grouped & $256$/$8$ & selection score, 2-stage & $0.25$
 & $99.9\%$ & $59.1\%$ & $0$\\
\bottomrule
\end{tabular}}
\caption{The routing-certificate verdict across families, at INT4 with
one quantizer (group-$32$ absmax RTN) and the pre-registered thresholds
fixed. The margin domain is dictated by the selection rule: without a
per-expert bias the selection order is the logit order, so a logit-domain
margin is exact; with a bias it is not, and the margin must be taken on
$s(z)+b$ and charged the scoring function's Lipschitz constant. One family needs more than a
change of domain: DeepSeek-V3.2 selects in \emph{two} stages --- top
groups by the sum of their two best member scores, then top-$k$ inside
those groups --- so stability requires both stages to hold, and the group
stage must be charged $4L\varepsilon_\infty$ rather than
$2L\varepsilon_\infty$ because a group score is a sum of two perturbed
terms. Ignoring that stage, as a flat-top-$k$ analysis would, admits
tokens that do flip. Under this discipline the certificate never fails anywhere
(\emph{viol.}\ is the number of tokens that cleared the certificate yet
flipped), and what varies is not correctness but \emph{usability} ---
governed by $k$, not by family, expert count or scoring function. The
last point is visible within the $k{=}8$ block alone: $128$, $256$ and
$384$ experts land within $0.002$ of one another. At
$k{=}8$ the gate would refuse $99.8$--$99.9\%$ of traffic; at $k{=}1$ it
refuses $35.2\%$ and admits the rest. The pre-registered branch that
fires for Llama-4-Scout is therefore ``alive'', not
``too small'': the routing certificate is a usable gate exactly
when a token commits to few experts.}
\label{tab:crossfamily}
\end{table}

\paragraph{Why the gate itself must stay exact (measured).} Applying
group-32 INT4 rounding to the gate weight alone yields logit noise
$\varepsilon_\infty$ with median $0.177$ --- $3$--$8\times$
the median margin --- and flips $63.2\%$ of
top-6 selections; the certificate would have to refuse
$99.5\%$ of tokens. This is the quantitative form of
the universal exclude-the-router practice, and our first
pre-registered arm returned it as a decisive negative.

\paragraph{The upstream arm: margins are hopeless even with the gate
exact.} The deployment question is different: with the gate exact, how
much routing noise does quantizing \emph{everything else} induce?
Under the production-style scope (experts only, mirroring shipped
MXFP4 checkpoints) at INT4, the margin binds on $93.7\%$ of tokens and
$58.3\%$ of top-6 selections actually flip; the aggressive scope
(experts + attention + dense MLP) at INT3 flips over $92\%$. A margin
gate deployed here would refuse nearly all traffic: pre-registered
verdict \emph{margins hopeless}.

\paragraph{The dissociation arm: flips are benign.} On the same token
stream and the same INT4-expert quantization, teacher-forced NLL moves
by a median of $0.0000$ and a 95th-percentile of $0.0011$ nats per
token ($n=33{,}620$). Routing flips on more than half the tokens;
quality does not move. Pre-registered verdict: \emph{flips benign}.
\paragraph{The natural-text arms: damage is a tail event and flips do
not mark it.} The repetitive-prompt NLL probe above is entropy-starved,
so we re-adjudicated on natural text (Gutenberg + code, 4k-token
prefixes) with a task-level control. Median damage stays nil
($\Delta$NLL $0.0002$, ARC-Easy $+0.8$pp with CI straddling zero;
flip rate $35.3\%$) --- but the 95th percentile rises to $0.518$
nats: the average-benign quantization injures a small tail of tokens,
exactly the structure that offline average calibration cannot see and
a request-level tail budget can. The final arm asks whether routing
flips at least \emph{mark} the tail: they do not. Reporting this
requires care, and we state the caveats before the number. First, the
aggregate contrast is degenerate for the same reason we flag it on
Qwen1.5-MoE below: \emph{any-layer} flipping saturates at $99.96\%$ of
$65{,}520$ tokens, leaving $29$ unflipped tokens carrying $2$ tail
events, so the aggregate risk ratio swings from $0.48$ to $1.45$ if a
single token changes cell --- it cannot separate ``uninformative'' from
the pre-registered revival threshold of $3\times$ enrichment. Second,
the statistic our probe computes is a \emph{risk ratio},
\begin{equation}
\mathrm{RR}\;=\;
\frac{\Pr(\text{tail}\mid\text{flip})}
     {\Pr(\text{tail}\mid\text{no flip})} ,
\label{eq:riskratio}
\end{equation}
not an odds ratio (the artifact field carries the older name); at these
incidences the two differ by about $1\%$, but they are different
quantities and we do not mix them. Third, the depth-group fallback we
use below was \emph{not} pre-registered --- the registered branches are
stated on the aggregate --- so we report it as the diagnostic that
replaces a degenerate statistic, not as a registered test.

With those stated: stratifying flips by depth band leaves the unflipped
side well-populated, and every band answers the same way
(Table~\ref{tab:depth}); each band is scored on all $65{,}520$ tokens, so
these are three views of one dataset rather than three independent
replications.

\begin{table}[htbp]\centering\small
\setlength{\tabcolsep}{6pt}
\begin{tabular}{@{}lrrrr@{}}
\toprule
Depth band & unflipped tokens & $\Pr(\text{tail}\mid\text{flip})$
& $\Pr(\text{tail}\mid\text{no flip})$ & risk ratio\\
\midrule
shallow & $12{,}590$ & $4.8\%$ & $5.7\%$ & $0.84$\\
mid     & $2{,}790$  & $4.9\%$ & $7.0\%$ & $0.71$\\
deep    & $1{,}180$  & $5.0\%$ & $6.6\%$ & $0.75$\\
\midrule
aggregate & $29$ & $5.0\%$ & $6.9\%$ & \emph{degenerate}\\
\bottomrule
\end{tabular}
\caption{Flip$\to$damage, stratified. Every band puts the risk ratio
below one --- flipping predicts \emph{less} damage, significantly so
($z\le-4.2$) in the two well-populated bands. The aggregate row is shown
only to make its degeneracy visible: any-layer flipping saturates at
$99.96\%$, leaving $29$ unflipped tokens carrying $2$ tail events, and a
single token changing cell moves the ratio from $0.48$ to $1.45$.}
\label{tab:depth}
\end{table} So the honest statement is
not that damage is independent of flipping but that flipping, where it
predicts anything, predicts \emph{less} damage --- in either reading, it
is not the marker a routing-invariance certificate would need. (The
$35.3\%$ figure quoted above is the \emph{per-layer} flip rate; the
any-layer rate that defines this contrast is $99.96\%$. Different
denominators, kept apart.) \subsection{How much of the refusal is the instrument?}
\label{sec:conservatism}
A negative result about a bound invites one objection above all others:
the bound is lazy. We take it seriously and measure it. Holding the
tokens, the quantizer and the pre-registered thresholds fixed, we relax
one assumption at a time and re-run the same nine captures.

\begin{table}[htbp]\centering\small
\setlength{\tabcolsep}{5pt}
\begin{tabular}{lrrrrr}
\toprule
& & \multicolumn{3}{c}{fraction of tokens admitted} &\\
\cmidrule(lr){3-5}
Model & $k$/$E$ & T0 (as pub.) & T1 & T2 & oracle\\
\midrule
Llama-4-Scout & $1$/$16$  & $64.8\%$ & $84.2\%$ & $84.2\%$ & $93.8\%$\\
Mixtral-8x7B  & $2$/$8$   & $61.1\%$ & $79.9\%$ & $79.9\%$ & $92.1\%$\\
gpt-oss-120b  & $4$/$128$ & $6.40\%$ & $47.9\%$ & $47.9\%$ & $75.5\%$\\
DeepSeek-V4-Flash & $6$/$256$ & $1.01\%$ & $22.6\%$ & $30.0\%$ & $62.3\%$\\
Qwen3-30B-A3B & $8$/$128$ & $0.23\%$ & $13.3\%$ & $13.3\%$ & $43.3\%$\\
MiniMax-M2.7  & $8$/$256$ & $0.19\%$ & $11.8\%$ & $19.7\%$ & $53.2\%$\\
GLM-5.2       & $8$/$256$ & $0.06\%$ & $6.60\%$ & $19.9\%$ & $52.4\%$\\
DeepSeek-V3.2 & $8$/$256$ & $0.06\%$ & $0.98\%$ & $6.17\%$ & $40.9\%$\\
Kimi-K2.5     & $8$/$384$ & $0.24\%$ & $11.2\%$ & $21.5\%$ & $53.2\%$\\
\bottomrule
\end{tabular}
\caption{Decomposing the refusal. \textbf{T0} is the certificate as
published: a single $\varepsilon_\infty$ per token, taken as the maximum
error over \emph{all} experts, times a global Lipschitz constant.
\textbf{T1} charges each expert its own error magnitude --- the binding
comparison needs two experts, not the worst of $384$. \textbf{T2} adds a
\emph{local} Lipschitz constant, the supremum of the scoring
derivative on $[z_i\pm|\Delta z_i|]$ rather than its global maximum; it
does nothing in the logit domain, where $L=1$ is exact. All three are
deterministic worst-case bounds and all three record zero soundness
violations. \textbf{oracle} is the fraction of tokens whose selected set
is in fact unchanged --- an upper bound no certificate can reach,
because reading it requires the perturbation's sign.}
\label{tab:ladder}
\end{table}

Three things follow. First, \emph{the published certificate is far from
its own limit}: T2 admits $26$--$314\times$ more traffic at $k{=}8$, and
stays sound everywhere. The $99.8\%$ refusal is not a fact about MoE
routing. Second, \emph{the $k$-law is mostly instrument}. Refitting
Eq.~(\ref{eq:klaw}) on each column gives
\begin{equation}
\underbrace{-0.943}_{\text{T0, as published}}
\;\longrightarrow\;
\underbrace{-0.266}_{\text{T2, tightened}}
\;\longrightarrow\;
\underbrace{-0.101}_{\text{oracle, physical}} ,
\label{eq:slopes}
\end{equation}
so about a tenth of the observed decay in $k$ is the models and the rest
is our bound degrading. Third, \emph{the residual gap is structural}:
even T2 is $2.5$--$6.6\times$ short of the oracle at $k{=}8$, and that
factor is the price of not knowing the perturbation's sign. A
deterministic certificate must assume the two experts at the boundary
move toward each other; real rounding never arranges that.

\paragraph{What a certificate that must actually run can do.}
T0--T2 all consume the \emph{realized} per-token error, which a
deployed gate cannot see --- obtaining $\varepsilon_\infty$ costs exactly
as much as computing the quantized routing it was meant to avoid. The
deployable question is different: given only that the perturbation lies
in some set, how much traffic survives? Table~\ref{tab:deployable}
answers it for two sets.

\begin{table}[htbp]\centering\small
\setlength{\tabcolsep}{5pt}
\begin{tabular}{lrrrrr}
\toprule
& & \multicolumn{3}{c}{deployable (perturbation \emph{direction} unknown)} &\\
\cmidrule(lr){3-5}
Model & $k$/$E$ & C0 ball & C1 ellipsoid & C2 conformal & oracle\\
\midrule
Llama-4-Scout & $1$/$16$  & $0.00\%$ & $31.96\%$ & $38.36\%$ & $93.8\%$\\
Mixtral-8x7B  & $2$/$8$   & $0.00\%$ & $20.89\%$ & $32.52\%$ & $92.4\%$\\
gpt-oss-120b  & $4$/$128$ & $0.00\%$ & $0.00\%$  & $0.01\%$  & $75.4\%$\\
DeepSeek-V4-Flash & $6$/$256$ & $0.00\%$ & $0.00\%$ & $0.00\%$ & $62.0\%$\\
Qwen3-30B-A3B & $8$/$128$ & $0.00\%$ & $0.00\%$ & $0.00\%$ & $43.5\%$\\
Kimi-K2.5     & $8$/$384$ & $0.00\%$ & $0.00\%$ & $0.00\%$ & $53.1\%$\\
\bottomrule
\end{tabular}
\caption{A certificate that can be run. \textbf{C0} knows only
$\|x\|_2$ and bounds each logit error by Cauchy--Schwarz; it admits
\emph{nothing}, on every model. \textbf{C1} replaces the ball by the
measured ellipsoid $\{\delta:\delta^{\!\top}C^{-1}\delta\le r^2\}$, with
the covariance $C$ and radius $r$ fitted on the first half of each
layer's tokens and evaluated on the second; it tightens the bound by
$3.9$--$18.5\times$ and turns $0.00\%$ into a third of traffic at
$k{=}1$, with zero violations on the held-out half. \textbf{C2} replaces
the extremal radius by a conformal one at $\alpha=0.05$, trading a
budgeted miscoverage for tightness with the same instrument used for
history extrapolation in the companion paper; its realized miscoverage is
$0$, so the binding constraint is the ellipsoid's dimension, not the
radius. Every deployable tier is $0.00\%$ at $k\ge4$.}
\label{tab:deployable}
\end{table}

The ellipsoid is not a lucky choice: the gate logit error has a stable
rank of $4.5$--$13.9$ regardless of whether the model has $8$ experts or
$384$, so the perturbation genuinely occupies about ten dimensions and
the anisotropy is real. Exploiting it fully still leaves a deterministic
certificate paying $\sqrt{\text{effective dimension}}$, and at $k\ge4$
that is the whole margin.

\paragraph{The certified property does not bound the served effect.}
There is a third objection to certifying set identity, and it is
logical rather than quantitative. Write $w$ for the routing weights over
the selected experts, renormalized as every implementation does.
Because the supports partition, the change in routing mass splits
exactly:
\begin{equation}
\underbrace{\tfrac12\|w'-w\|_1}_{\text{routing TV}}
\;=\;
\underbrace{\tfrac12\!\!\sum_{i\in S\triangle S'}\!\!|w'_i-w_i|}
      _{\text{the set changed}}
\;+\;
\underbrace{\tfrac12\!\!\sum_{i\in S\cap S'}\!\!|w'_i-w_i|}
      _{\text{weights drifted}} ,
\label{eq:tvsplit}
\end{equation}
and the certificate speaks only to the first term. Measured on the same
captures, the second is not negligible: tokens whose set is
\emph{unchanged} --- exactly the tokens a passing certificate covers ---
still move $0.0098$--$0.0376$ of their routing mass at the median and up
to $0.175$ (over the eight models with $k\ge2$; at $k{=}1$ the single
expert carries weight $1$ by construction, so drift is identically zero
and the model is excluded rather than counted as evidence). A flip, meanwhile, moves $0.10$--$0.33$ at the median rather
than the vanishing amount one might expect, because top-$k$
renormalization leaves the marginal expert a weight of order $1/k$, not
of order zero. So the quantity the certificate protects is within a
small factor of the quantity it leaves entirely unbounded. Proving the
set is stable does not bound the served effect, at any tightness.

\paragraph{The same decomposition settles a serving question.}
The binding rate has an inverted reading. If the certificate binds
because $s_{(k)}$ and $s_{(k+1)}$ are nearly tied, the marginal expert
is nearly interchangeable --- so a server short of memory might keep
only a fraction $\rho$ of experts resident and substitute the
best-scoring resident expert whenever a selected one is absent. At equal
bytes this competes directly with quantizing every expert: $\rho E$
experts at $16$ bits costs what $E$ experts at $16\rho$ bits cost, so
$\rho=1/4$ is the INT4 comparison. The question is about
\emph{substituting} experts, not offloading them --- a system that
fetches the absent expert computes the right answer and pays latency,
and nothing here speaks to that.

The first result is exact, and it is a property of the renormalization
every implementation performs. Let $u_i\ge0$ be the per-expert score the
gate normalizes over the selected set, $U=\sum_{i\in S}u_i$, and
$K=S\cap S'$. Then
\begin{equation}
\mathrm{TV}(w,w')\;=\;1-\frac{\sum_{i\in K}u_i}{\max(U,U')} ,
\label{eq:substtv}
\end{equation}
an identity, not a bound (machine-checked, \texttt{subst\_tv}). The
right-hand side depends on $S'$ only through the total $U'$: \emph{which}
experts are substituted in does not appear, and when the substitutes are
weaker ($U'\le U$) even $U'$ drops out, leaving exactly the routing mass
that was not resident. Choosing substitutes by score, choosing them at
random, and dropping them outright are therefore indistinguishable in
routing TV (\texttt{tv\_cannot\_separate}). On the nine captures the
identity holds to $2.4\times10^{-7}$; the three policies agree
token-for-token on every token for the five models whose weight order
matches their selection order, and on $82$--$99\%$ of tokens for the
four with a per-expert bias, the residual being exactly the $U'>U$ case
Eq.~(\ref{eq:substtv}) still covers.

That left the equal-byte comparison undecidable in TV alone, and we
pre-registered it as such: TV \emph{understates} the quantized arm,
which also perturbs the expert outputs TV cannot see, and by
Eq.~(\ref{eq:substtv}) it might \emph{overstate} the resident arm, whose
substitutes are score-adjacent (median global rank $1$--$11$ at
$\rho=1/4$, when the model asked for its top $1$--$8$). Two biases in
opposite directions decide nothing, so the verdict went to $\Delta$NLL.

The measurement removes both doubts at once. On DeepSeek-V2-Lite
($E{=}64$, $k{=}6$; residency calibrated on a disjoint corpus split;
gate-weight replication verified against the module itself to $10^{-4}$
before any number was taken; base accuracy $0.524$, identical to the
INT4 arm's), serving from a quarter of the experts costs $\Delta$NLL
median $1.055$ nats (CI $[0.489,1.617]$) and $-20.8$ accuracy points.
Half the experts already costs $0.400$ nats and $-16.2$ points; an
eighth costs $2.130$ nats and $-21.4$ points, so the curve is steep from
the very first byte saved and there is no gentle regime to operate in.
The
equal-byte comparator, INT4 on \emph{every} expert under the same
protocol, costs $2.5\times10^{-4}$ nats and $+0.8$ points --- a factor of
$4\times10^{3}$ in median $\Delta$NLL, in favour of the arm that touches
every expert rather than removing some. And substitution policy is worth
nothing: choosing by score lands within $8\%$ of choosing at random
(median ratio $1.08$, against a pre-registered $3\times$ bar for ``TV is
blind to something real''). That second fact retires the ``TV overstates
residency'' caveat --- TV cannot see substitute identity because
substitute identity does not matter --- and the comparison closes in the
direction TV pointed (Table~\ref{tab:equalbyte}, quantized arm ahead on
all nine models by $3.0$--$15.5\times$).

The contrast also blocks an inference. It is tempting to read the flip
experiments as ``experts are redundant'', and from there to expert
pruning, skipping, or substitution at serving time. They do not license
that. Under quantization $58.3\%$ of tokens change their expert set for
free, but every expert remains available and every token still receives
a set the router would rank at the top; under residency three quarters
of the experts are unavailable to every token at every layer, and the
cost is three orders of magnitude larger. We resist naming the mechanism
that separates the two. The obvious candidate --- that what is robust is
the router's own preference, so a self-consistent perturbation is safe
and an imposed one is not --- is ruled out by the replay experiment
below, where imposing the \emph{unquantized} router's choice on
quantized experts also costs nothing. A second candidate, that damage
tracks whether a swap leaves the perturbation band
$2L\varepsilon_\infty$, is ruled out by direct measurement: on the
fine-grained models the residency substitution's score gap is
$0.12$--$0.59$ of that band, i.e.\ \emph{inside} it, and still
catastrophic. Both accounts were ours, and both were refuted by the next
measurement; we report the measurements and leave the mechanism open.

One warning belongs beside Eq.~(\ref{eq:substtv}), because it is the
natural way to misuse it. The identity gives routing TV \emph{exactly},
which invites budgeting residency by TV. These two arms forbid that.
INT4 quantization moves $0.060$ of routing mass and costs
$2.5\times10^{-4}$ nats; residency at $\rho{=}1/4$ moves $0.198$ --- a
factor of $3.3$ more --- and costs $1.055$ nats, a factor of
$4\times10^{3}$. Routing TV is not a damage currency that transfers
across intervention types. Use the identity for what it is exact about,
which is mass, and measure quality separately.

The same protocol locates the depth at which weight quantization itself
stops being free, which is not where the $4$-bit production convention
puts it. With plain round-to-nearest --- no calibration set, no Hessian,
no search --- expert weights at INT4 cost $\Delta$NLL median
$0.00025$ nats and $+0.8$ accuracy points (CI $[-0.6,2.2]$, i.e.\
indistinguishable from zero); at INT3, $0.00680$ nats and $-2.6$ points
(CI $[-4.8,-0.6]$); at INT2, $1.812$ nats and $-16.6$ points
(Table~\ref{tab:bitfloor}). The cliff is between three and two bits. This reproduces, with the weakest
quantizer available, a picture already established with a calibrated
one: uniform $3$-bit expert quantization under GPTQ is reported to cost
$1.9$ points of average accuracy on Mixtral while $2$-bit costs $14.0$.
We include the sweep as an anchor for the replay comparison below, not
as a finding, and we state the asymmetry rather than let a reader
mistake it: RTN succeeding at a depth makes a claim stronger, while RTN
failing at a depth says nothing about whether a calibrated quantizer
reaches it --- and at three bits the published GPTQ result says it
does.

\begin{table}[htbp]\centering\small
\begin{tabular}{@{}lrrr@{}}
\toprule
expert weights & $\Delta$NLL (median) & accuracy & CI\\
\midrule
INT4 & $0.00025$ & $+0.8$ pts & $[-0.6,2.2]$\\
INT3 & $0.00680$ & $-2.6$ pts & $[-4.8,-0.6]$\\
INT2 & $1.812$   & $-16.6$ pts & ---\\
\bottomrule
\end{tabular}
\caption{The bit floor under the weakest quantizer. Plain
round-to-nearest on expert weights only --- no calibration set, no
Hessian, no search. INT4 is indistinguishable from zero, INT3 is a
small but resolvable loss, INT2 collapses; the cliff is between three
and two bits. We include this as an anchor for the replay comparison,
not as a finding, and the asymmetry matters: RTN \emph{succeeding} at a
depth makes a claim stronger, while RTN \emph{failing} at a depth says
nothing about whether a calibrated quantizer reaches it.}
\label{tab:bitfloor}
\end{table}

\section{Does preserving the original routing help?}
\label{sec:replay}
The certificate is dead as a gate; the instinct behind it is not. Every
line of prior work that protects routing --- consistency losses,
flip-rate quantizer selection, full-precision router carve-outs ---
rests on a premise the certificate never had to test: that keeping the
original expert assignment is \emph{good for the output}. This section
tests that premise directly, by replaying full-precision routing into a
quantized model and measuring what comes back.

\paragraph{The replay instrument.}
What does preserving the routing actually buy? Routing-consistency
calibration losses, flip-rate-based quantizer selection, and the
universal exclusion of the gate from quantization
(\S\ref{sec:related}) all pay for the same thing, and its value can be
measured directly: quantize the experts, then replay the unquantized
model's $(\mathrm{topk\_idx},\mathrm{topk\_weight})$ into the quantized
model, call for call. Two prior reports run this comparison at extreme
depths and find replay helps --- EAC-MoE~\cite{eacmoe2025} at $2$--$3$
bits ($0.36$ on DeepSeek-MoE-16B, $0.44$ on Mixtral), and
MoBiE~\cite{mobie2026} at $1$-bit ($3.44$ perplexity on
DeepSeek-V2-Lite, $2.37$ on OLMoE). We treat only the first as an
anchor: MoBiE was withdrawn by its authors in April 2026 citing
derivation errors, so we cite its operating point for scope and take
none of its numbers as evidence. We reproduce the
comparison rather than dispute it, and contribute the point neither
measured: the depth production actually ships --- the MXFP4
\texttt{gpt-oss} release and the \texttt{w4a16} checkpoints all sit at
four bits.

Our arms use \emph{bit-identical} expert weights and differ only in the
gate's output. Alignment is checked per call (layer, ordinal, shape),
and we record the \emph{override rate} --- the share of gate calls
whose replayed selection differs from what the module would have chosen
--- because a tie between arms that never differ would be vacuously
true. That rate is $27.6\%$ at INT4, and the \textsc{self} arm
reproduces the published INT4 figures bit-exactly as a control. Both
design choices bias the setup \emph{towards} finding a replay
advantage: we quantize experts only (EAC-MoE also quantizes attention,
so its routing changes carry noise unrelated to expert error), and we
use the weaker quantizer, plain round-to-nearest, which perturbs
routing more than a deployed GPTQ system would.

\paragraph{At the shipped depth it buys $0.75\%$.}
Preserving the routing at INT4 recovers $16.6\%$ of the quantization
damage, which is $0.026$ perplexity on a base of $3.48$ ---
$0.75\%$. Both halves matter: the mechanism is not weak, the damage it
recovers a share of is small. One caveat on our own adjudication,
stated rather than quietly fixed: the pre-registered rule fired ``self
wins'' through an accuracy clause written as a bare threshold with no
confidence interval --- unlike every other criterion in this paper ---
while the clause that does carry one points the other way. The recorded
verdict stands as it fired; the honest reading is that the arms are
practically indistinguishable.

\paragraph{The recovered fraction is invariant to everything we can
turn.}
Write $\Delta_{\mathrm{self}}$ for the damage the quantized model does
when it routes itself and $\Delta_{\mathrm{replay}}$ for the damage
that remains once the full-precision routing is replayed into it, both
measured against the unquantized model on the same tokens. The quantity
this paper is about is the fraction of the damage that replay takes
back:
\begin{equation}\label{eq:share}
  R \;=\; \frac{\Delta_{\mathrm{self}}-\Delta_{\mathrm{replay}}}
                {\Delta_{\mathrm{self}}} ,
  \qquad
  \Delta_{x} \;=\; \mathrm{NLL}_{x}-\mathrm{NLL}_{\mathrm{fp16}} .
\end{equation}
$R$ is what every ``routing consistency helps'' claim is implicitly
about, and it is the column the sweeps below move --- or fail to move.
Four sweeps ask what it responds to. Depth ($4$, $3$,
$2$ bits at fixed group), group size ($16$ to $256$ at fixed four bits,
which decouples nominal depth from how much routing actually moved),
quantizer (RTN against GPTQ --- ours, with a per-layer Hessian check:
reconstruction error beats RTN on $5070$ of $5070$ expert matrices,
median $2.9\times$, end-to-end damage improved by $23\%$), and
perturbation scope (experts only, against experts plus attention plus
dense MLP --- $5181$ matrices, routing change $45.1\%$). Table~\ref{tab:invariant} is the result.

\begin{table}[htbp]\centering\small
\begin{tabular}{@{}lrrrr@{}}
\toprule
config & routing changed & $\Delta$NLL (self) & recovered & CI\\
\midrule
$4$-bit, $g16$  & $24.4\%$ & $0.032$ & $15.6\%$ & $[7.3,23.9]$\\
$4$-bit, $g32$  & $27.6\%$ & $0.044$ & $16.6\%$ & $[8.8,25.5]$\\
$4$-bit, $g64$  & $30.7\%$ & $0.055$ & $14.8\%$ & $[8.7,21.8]$\\
$4$-bit, $g128$ & $33.5\%$ & $0.067$ & $17.4\%$ & $[9.9,26.1]$\\
$4$-bit, $g256$ & $36.0\%$ & $0.084$ & $18.9\%$ & $[11.1,27.6]$\\
$4$-bit, GPTQ   & $26.8\%$ & $0.033$ & $15.8\%$ & $[7.8,25.1]$\\
$4$-bit, armB   & $45.1\%$ & $0.105$ & $18.6\%$ & $[10.4,27.5]$\\
$3$-bit, $g32$  & $52.5\%$ & $0.256$ & $11.7\%$ & $[7.1,17.1]$\\
$2$-bit, $g32$  & $88.1\%$ & $2.807$ & $-7.5\%$ & $[-14.0,-2.3]$\\
\midrule
\multicolumn{5}{@{}l}{\emph{other models ($4$-bit, $g32$), and a second
evaluation domain:}}\\
DS-MoE-16B      & $33.1\%$ & $0.040$ & $16.0\%$ & $[9.6,23.2]$\\
\quad on WikiText-2 & --- & $0.023$ & $7.5\%$  & $[2.5,12.8]$\\
Qwen3-30B-A3B   & $24.5\%$ & $0.050$ & $12.4\%$ & $[1.8,22.7]$\\
\quad on WikiText-2 & --- & $0.016$ & $9.0\%$  & $[-1.8,20.2]$\\
Kimi-Linear-48B & $43.0\%$ & $0.066$ & $16.9\%$ & $[9.3,24.6]$\\
\quad on WikiText-2 & --- & $0.016$ & $22.6\%$ & $[16.7,28.6]$\\
\bottomrule
\end{tabular}
\caption{The invariant, and every knob we turned trying to move it.
``recovered'' is the fraction of the quantization damage that replaying
the full-precision routing takes back; CI is the paired bootstrap
interval. The first eight rows hold one model fixed and vary bit depth,
quantization group size, quantizer, and perturbation scope --- routing
change spans $24$--$53\%$ and damage a factor of eight, yet every
interval overlaps every other. The bottom rows carry the same protocol
to three further models and a second evaluation domain. The two-bit row
is the exception that \S\ref{sec:replay} is about: it is the only
entry whose interval excludes zero from below, and it is past the
damage cliff. Read together with Fig.~\ref{fig:reversal}: a constant
share up to the cliff, a sign change after it.}
\label{tab:invariant}
\end{table}

Every interval in the first eight rows overlaps every other, while
routing change spans $24$--$53\%$, damage spans a factor of eight, the
quantizer's weight-reconstruction error improves $2.9\times$, and the
perturbation scope triples in parameter count. The bottom rows extend
the same protocol across models and evaluation domains:
DeepSeek-MoE-16B (the same $64{+}2$/top-$6$ family) and Qwen3-30B-A3B
(a different vendor, $128$ experts, top-$8$, no shared expert, and a
plain-linear gate whose logits we replay outright), each evaluated both
on our corpus and on WikiText-2. All eight confidence intervals overlap
the original --- including Kimi-Linear-48B, whose gate is a different
mechanism entirely (sigmoid scoring with an additive correction bias,
the aux-loss-free design production MoEs ship, atop linear attention)
and whose routing moves $43\%$ at INT4, far more than the softmax
models' $25$--$33\%$. The recovered share, $8$--$17\%$ on our corpus,
is now flat across four models, two gate mechanisms, two evaluation
domains, and the four engineering knobs. In absolute terms the
recovery grows with the damage --- $0.026$, $0.132$, $-13.522$
perplexity across the depth sweep --- but the \emph{fraction} does not
move. Two of these sweeps were pre-registered as refutations of our own
hypotheses (a rising share under GPTQ against RTN, $16.6\%$
[$8.4,25.0$] versus $15.8\%$ [$7.8,25.1$]; a family signature under
armB, two points against a fifteen-point bar) and both died. We also
withdraw an argument an earlier draft built on the depth sweep alone
--- that routing change, not bit depth, is the axis these effects live
on: the group sweep varies routing change by half again at fixed depth
with no movement in the fraction. What survives is simpler: over the
usable range, replay recovers a roughly constant share, near $15\%$, of
whatever damage the quantizer does. A constant share explains why this
literature reports large numbers and we report a small one without
anyone being wrong --- $3.44$ perplexity of recovery when binarization
costs $12.5$, $0.026$ when four-bit RTN costs $0.16$. What stays open
is why one published comparison implies a share near $53\%$: we ran our
protocol on that paper's own model (DeepSeek-MoE-16B) and its own
evaluation domain (WikiText-2) and measured $7.5$--$16\%$ --- if
anything \emph{lower} on WikiText-2 --- so model, domain, depth,
quantizer, and scope are all excluded by measurement. What remains is
the composition of protocol differences or the semantics of the
published table under our unit conversion, and we state that rather
than guess.

\begin{figure}[htbp]\centering
\includegraphics[width=\linewidth]{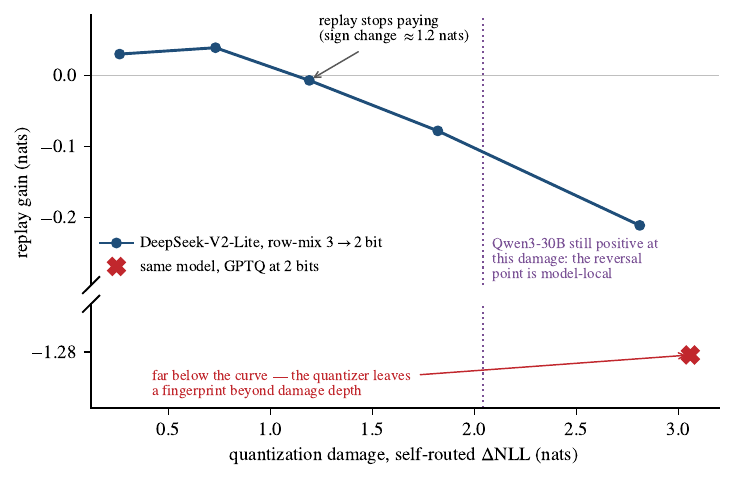}
\caption{Replay stops paying, and where it stops is a property of the
model rather than of the bit depth. Each point is a paired measurement
on DeepSeek-V2-Lite: quantize the experts, then either let the
quantized model route itself or replay the full-precision routing call
for call. Damage is swept continuously by quantizing a random fraction
of expert rows to two bits instead of three, so the axis is realized
loss rather than a nominal setting; the $p{=}0$ endpoint reproduces the
depth sweep bit-exactly and the $p{=}1$ endpoint is its INT2 point. The
gain declines monotonically and crosses zero near $1.2$ nats --- past
that, aligning to the full-precision router is a net harm. Two controls
say the crossing is not a threshold on damage alone. Qwen3-30B carries
$2.04$ nats and is still significantly positive, so no
model-independent threshold exists (the pre-registered no-crossing
verdict fired). And our GPTQ at two bits lands far below the curve at
the damage it produces, so the quantizer leaves a fingerprint the
damage axis does not capture --- which is why we report the reversal as
model-local and quantizer-sensitive rather than as a law. Note the
broken vertical axis: the GPTQ point is six times the largest
row-mix value.}
\label{fig:reversal}
\end{figure}

\paragraph{Past the cliff, the router switches sides.}
The one effect outside noise in the table reverses sign, and it is not
a single-point curiosity. Replaying the original routing at two bits
costs $7.5\%$ \emph{more} than letting the quantized model route
itself; the same reversal reproduces on DeepSeek-MoE-16B ($-10.4\%$, CI
$[-15.5,-5.8]$ on our corpus; $-2.5\%$, CI $[-4.9,-0.4]$ on WikiText-2)
and, largest of all, under our GPTQ at two bits ($-42\%$ of a $3.058$
nat loss, CI on the paired gain $[-1.618,-0.963]$). Harmful replay is
therefore robust across two models, two evaluation domains, and two
quantizers --- but it is not universal, and the boundary is itself a
finding. Qwen3-30B, pushed to $3.33$ nats of damage (past the depth
where V2-Lite reverses) with $95.6\%$ of its routing moved, still shows
significantly \emph{positive} replay gain ($+4.3\%$, CI $[2.3,6.0]$):
the pre-registered no-crossing verdict fired, and ``every model has a
reversal point'' is dead. What the per-token decomposition adds is that
these regimes are less different than their net signs suggest. The net
share is the residue of two nearly cancelling flows. Splitting the
per-token gain $g_t=\ell_{\mathrm{self}}(t)-\ell_{\mathrm{replay}}(t)$
by sign,
\begin{equation}\label{eq:flows}
  \sum_t g_t \;=\;
  \underbrace{\textstyle\sum_{g_t>0} g_t}_{G^{+}}
  \;-\;
  \underbrace{\textstyle\sum_{g_t<0} |g_t|}_{G^{-}} ,
  \qquad
  G^{+}=2816,\; G^{-}=2343 \ \text{nats at INT4},
\end{equation}
so replay harms $47\%$ of tokens \emph{at the deployment depth} where
its net effect is positive, and tail effects (a $\pm0.5$ nat token at
p99) run seventy times the net mean. Under Qwen3's deepening sweep the
balance tilts exactly as a reversal-in-progress would ($53.8\%$ of
tokens helped at $2.45$ nats of damage, $49.9\%$ at $3.33$), it simply
has not crossed. A consistency objective that looks mildly helpful in
aggregate is, at every operating point we measured, hurting nearly half
the tokens it touches. What controls it is sharper than we first guessed, and two
of our own hypotheses died establishing that. Routing-change rate does
not: Qwen3-30B at two bits moves $88.1\%$ of its gate calls ---
exactly V2-Lite's rate --- yet replay still \emph{helps} there
($+10.0\%$/$+10.2\%$ across the two domains), so identical drift
carries opposite signs. A model-independent damage threshold does not
either: interpolating between three and two bits by quantizing a random
fraction of expert rows (the row-mix sweep, with the $p{=}0$ endpoint
reproducing the depth sweep bit-exactly at $+0.02992$) shows V2-Lite's
gain crossing zero smoothly near $1.2$ nats of damage, while Qwen3 is
still firmly positive at $2.04$. What survives is model-local: within a
model, the replay gain declines monotonically with damage and crosses
zero at a measurable point --- $+0.030$ at $0.26$ nats, $+0.039$ at
$0.73$, $-0.007$ at $1.19$, $-0.078$ at $1.82$, $-0.211$ at $2.81$ ---
and one pre-registered prediction survived contact (damage beyond the
RTN two-bit point implies reversal; GPTQ-2bit landed at $3.058$ nats,
predicted negative, measured negative) while its stronger form did not
(the GPTQ point falls far below the row-mix curve, $-1.284$ against an
extrapolated $\approx-0.25$: the quantizer leaves a fingerprint beyond
damage depth). A side observation we report without an account: our
GPTQ at two bits still beats RTN on per-layer reconstruction --- the
in-run check it must pass --- yet is \emph{worse} end-to-end ($3.058$
against $2.807$ nats), the layer-greedy objective decoupling from the
served loss at extreme depth. Figure~\ref{fig:reversal} puts the sweep,
the two controls, and the crossing on one axis.

This collides, at the level of sign, with the published replay
comparisons. EAC-MoE's operating point is GPTQ at $2$--$3$ bits on
DeepSeek-MoE-16B, where it reports that replaying full-precision
routing \emph{helps}; on that same model and its own evaluation domain
our isolated protocol measures replay as harmful. We list the protocol
differences that remain (their simultaneous $4$-bit attention
quantization, GPTQ group-$128$ against our group-$32$, sliding-window
perplexity against our block protocol, and possibly the semantics of
their published table under our unit conversion) and state the
conflict rather than adjudicate it from our side alone.

The repair experiment gives the same regime change from the other
side. Fine-tuning \emph{only} the gate ($0.02\%$ of parameters, kept in
\texttt{bf16} by universal convention, so the repair is
deployment-free) against the full-precision teacher recovers $29.4\%$
of INT2 damage ($30.1\%$ placebo-adjusted) --- reproducing, on uniform
RTN and a different model, the magnitude GEMQ reports for router
fine-tuning on its mixed-precision assignment --- but only $0.5\%$ of
INT3 damage ($9.0\%$ after subtracting the placebo, and the placebo
matters: the same training applied to the \emph{unquantized} model is a
net harm of $0.022$ nats, CI $[0.013,0.031]$, because there is nothing
to repair and the gate simply overfits the calibration set). Two
disclosures attach. Our convergence criterion misfires on the placebo
arm --- a KL that starts at zero cannot ``converge'' --- so that run's
automatic verdict reads invalid through a rule that is a category error
for the arm it judged, and we leave it as fired. And the INT2 repair
that looks large in NLL does not arrive on the task: ARC moves from
$0.358$ to $0.340$, the domain-shift failure GEMQ's own ablations warn
about. Table~\ref{tab:repair} collects the arms.

\begin{table}[htbp]\centering\small
\begin{tabular}{@{}lrrl@{}}
\toprule
quantized at & recovered & placebo-adjusted & task (ARC)\\
\midrule
INT3 & $0.5\%$  & $9.0\%$  & ---\\
INT2 & $29.4\%$ & $30.1\%$ & $0.358\to0.340$\\
\bottomrule
\end{tabular}
\caption{Gate-only repair: worthless at the shipped depth, substantial
past the cliff --- the same regime change as replay, approached from
the opposite direction. Fine-tuning the $0.02\%$ of parameters that
convention already keeps in \texttt{bf16}, against the full-precision
teacher. The placebo column matters because the same training applied
to the \emph{unquantized} model is a net harm of $0.022$ nats (CI
$[0.013,0.031]$): with nothing to repair, the gate simply overfits the
calibration set. And the INT2 recovery that looks large in NLL does not
arrive on the task.}
\label{tab:repair}
\end{table}

\paragraph{What the damage is made of.}
One more cut of the per-token account reframes what expert quantization
damage \emph{is}. Consider an oracle that runs both routings and keeps,
for each token, whichever one predicts better --- the same per-token
losses as \eqref{eq:flows}, now taken at their minimum rather than
summed with signs:
\begin{equation}\label{eq:oracle}
  R_{\mathrm{oracle}} \;=\; 1 \;-\;
  \frac{\sum_t \min\!\bigl(\ell_{\mathrm{self}}(t),
                           \ell_{\mathrm{replay}}(t)\bigr)
        - \sum_t \ell_{\mathrm{fp16}}(t)}
       {\sum_t \ell_{\mathrm{self}}(t) - \sum_t \ell_{\mathrm{fp16}}(t)} .
\end{equation}
It is not deployable --- choosing the minimum needs the answer --- but
it bounds what any per-token routing policy could ever buy. At the
shipped depth this oracle eliminates $98.6\%$ of all quantization
damage on DeepSeek-V2-Lite and $99.9\%$ on Kimi-Linear-48B: almost every
damaged token has at least one good routing available, and the loss is
not destroyed capability but a per-token binary choice made wrong. Past
the cliff the same oracle recovers only $14$--$22\%$ (V2-Lite, DeepSeek-MoE,
and Qwen3 agree) --- there the representations themselves are broken
and no routing choice repairs them. The two regimes differ not in
degree but in the \emph{kind} of damage, and the oracle gap poses the
constructive question this account leaves open: whether a label-free,
per-token selector can claim any useful part of that $99\%$. The oracle
uses the answer to choose, so it is an anatomy, not a system. We did
run the cheapest label-free selectors over the same pair of arms ---
pick the arm with lower output entropy, higher top-$1$ probability, or
larger top-$1$/top-$2$ margin --- and none beats \emph{not selecting at
all}: the best claims $12.2\%$ of the oracle against $16.8\%$ for
always replaying, barely above random's $8.6\%$, with the two arms
agreeing on the argmax for $95.7\%$ of tokens. The signal that
separates the good routing from the bad lives in the tails of the
output distribution, invisible to head confidence; and gate-level
learning, we showed above, recovers nothing at this depth either. The
$99\%$ is real and, so far, unreadable at any price we know how to
pay --- we state it as the open boundary of what routing choice could
ever be worth.

\paragraph{The account is rank-one over documents.}
Where the per-token account is unreadable, the per-document account has
exact structure. Stacking the per-document net replay gains of nine
configurations (four models, both evaluation domains, depths from the
shipped four bits to reversal, with and without the shared experts)
into a $9\times32$ matrix and factoring it, the first component carries
$75.7\%$ of the variance and its per-configuration loadings match the
sign of every configuration's net share, nine of nine --- including a
marginal reversal whose own confidence interval still straddles zero,
and the shared-expert-excluded arm at four bits, whose share of
$15.6\%$ (CI $[6.3,25.1]$) also confirms that the invariant ignores
perturbation composition.
The account is, to first order, an outer product: a per-document
sensitivity $s(\mathrm{doc})$ that does not know about the model, times
a per-configuration direction $c(\mathrm{config})$ that does not know
about the text. This is why the effect transfers across models
(document-level $r=0.83$ between the two DeepSeek-family models): $s$
is a property of the text. And $s$ has a free proxy: its Spearman
correlation with the document's \texttt{zlib} compression ratio is
$+0.72$ ($+0.80$ on our corpus), with the extremes telling the story
--- the most sensitive documents are entity-dense prose (chart
listings, fiction), the immune ones are boilerplate code, tables of
contents, and formulaic narration. Redundant text is nearly immune to
expert quantization; what the experts are needed for, and what their
quantization endangers, is incompressible information. The
example-level analogue of this concentration (error focused on few
inputs, rank correlation $0.82$ across quantization methods) has been
reported for dense LLMs; the document level, the cross-model transfer,
the routing axis, and the zero-cost proxy are what our account adds.

The structure also says precisely why the per-token selectors of the
previous paragraph had to fail, and what to do instead. Token-level
harm has no stable identity --- a token's sign at four bits is
independent of its sign at two ($P=0.52$ either way) --- so there is
nothing token-local to learn; this is the known failure condition for
confidence-based deferral, whose signals carry no information about the
\emph{difference} between two near-identical arms, and the two arms'
disagreements concentrate exactly where both are uncertain. At the
document level the choice is learnable: probing each document's first
tokens with both routings and committing the remainder to the better
prefix arm captures most of the available document-level gain in the
benign regime and, in the reversal regime, avoids the bulk of the
catastrophe --- though a systematic sweep shows the probe only beats
the best fixed policy in about half the cells, its failures driven by
directional uncertainty on mid-sensitivity documents rather than
estimation noise. The deployable reading is a filter, not a router:
\texttt{zlib}-screen documents with near-zero sensitivity (nothing is
at stake there), probe the rest with a long prefix, and let the
per-configuration direction --- which the pre-registered sweeps above
already measure --- decide the default arm.

\paragraph{Where in depth the effect lives, and how it travels.}
Decomposing the replay gain by layer group --- the first knob we tried
that partitions rather than scales --- shows the $16.6\%$ is not spread
evenly (Table~\ref{tab:layergroups}): replaying only the shallow third
of the routers (layers
$0$--$8$) recovers nothing ($-1.2\%$, CI $[-3.2,0.5]$), the middle
third recovers $5.0\%$ $[2.0,8.3]$, and the deep third $8.6\%$
$[4.2,13.1]$, itself split evenly ($3.9\%$/$4.3\%$) rather than peaked
at the last layers; the groups add to $12.4\%$, the remaining $4.2$pp
being a document-level multiplicative interaction that rides the same
$s(\mathrm{doc})$ axis (the deep group's per-document structure
correlates with $s$ at $0.94$). Two candidate explanations died on
contact. Per-layer routing decisiveness is flat across depth on this
model ($\rho=-0.02$ with layer index), so the deep concentration is not
``deeper routers are more decisive''. And an absorption account ---
shallow routing errors get repaired by later layers --- predicts that
hidden-state differences injected by shallow replay should decay with
depth; measured, they do the opposite, growing monotonically from a relative
$0.021$ at the injection boundary to a peak of $0.152$ near the output
--- amplification by $\sim4\times$ along the residual stream. The surviving fact is
a decoupling: shallow routing changes produce the \emph{largest}
propagated hidden-state drift and essentially \emph{no} loss effect,
while deep routing changes produce the smallest drift and most of the
effect.
\begin{table}[htbp]\centering\small
\begin{tabular}{@{}lrrl@{}}
\toprule
routers replayed & recovered & CI & propagated drift\\
\midrule
shallow third (layers $0$--$8$) & $-1.2\%$ & $[-3.2,0.5]$ & largest\\
middle third                    & $5.0\%$  & $[2.0,8.3]$  & \\
deep third                      & $8.6\%$  & $[4.2,13.1]$ & smallest\\
\midrule
sum of the three groups         & $12.4\%$ & & \\
all routers (measured jointly)  & $16.6\%$ & & \\
\bottomrule
\end{tabular}
\caption{Where the recovered share lives, and the decoupling that
explains why the obvious account fails. Replaying only one third of the
routers at a time: the shallow third recovers nothing, the deep third
most of it, and the three groups fall $4.2$pp short of the joint
measurement --- a document-level multiplicative interaction on the same
sensitivity axis. The absorption account (shallow errors get repaired
downstream) predicts hidden-state differences from shallow replay
should \emph{decay} with depth; measured, they grow monotonically from
a relative $0.021$ at the injection boundary to $0.152$ near the
output. So shallow routing changes produce the largest propagated drift
and essentially no loss effect, while deep ones produce the smallest
drift and most of the effect: functional sensitivity tracks distance to
the output, not magnitude of perturbation.}
\label{tab:layergroups}
\end{table}

 Functional sensitivity tracks distance to the output, not
perturbation magnitude --- the hidden-space rerun of this paper's
recurring lesson that drift does not price damage. This depth profile
is also orthogonal to the known weight-quantization one: weight error
is reported to hurt most when injected \emph{shallow} (it compounds
through depth), routing error only matters \emph{deep}. The two damage
channels of a quantized MoE run in opposite directions along depth,
which is why bit-allocation folklore (protect early layers, protect the
shared expert) and routing-consistency folklore (align everywhere)
cannot both be responding to the same thing --- and why per-layer
replay, which no prior work reports, was needed to see it.

\paragraph{What this closes.}
One structural thread runs through all three failures, and the
document-level account makes it measurable. The margin certificate
watches where routing is \emph{hesitant} --- that is what binding means
--- and hesitant routing is precisely where experts are nearly
interchangeable and swaps are harmless. The measured effects live at
the other end: the per-document sensitivity $s$ correlates at $+0.77$
with how \emph{decisive} the router is, per-token effect magnitudes
concentrate $2.4$--$5.1\times$ in the most decisive quintile on our
corpus (though only weakly, $1.2$--$1.7\times$, on WikiText-2, a domain
dependence we report rather than smooth over), and even the harm that
replay inflicts past the cliff falls $1.7$--$1.8\times$
disproportionately in that same decisive quintile --- the region every
margin certificate passes without a second look. The three negatives of
this paper are, in this light, one mistake seen three times: the
protective instinct guards the router where it hesitates, and expert
quantization matters where it does not (Table~\ref{tab:onemistake}).

\begin{table}[htbp]\centering\small
\begin{tabular}{@{}lll@{}}
\toprule
measured quantity & where it concentrates & value\\
\midrule
certificate binds & hesitant routing (small margin) & $94$--$100\%$\\
document sensitivity $s$ & decisive routing & $\rho=+0.77$\\
per-token effect magnitude & most decisive quintile
  & $2.4$--$5.1\times$\\
\quad same, on WikiText-2 & & $1.2$--$1.7\times$\\
harm from replay past the cliff & most decisive quintile
  & $1.7$--$1.8\times$\\
\bottomrule
\end{tabular}
\caption{One mistake, seen three times. Everything the protective
instinct guards sits at one end of the decisiveness axis and everything
that matters sits at the other. A margin certificate binds exactly
where routing hesitates --- which is where the experts are nearly
interchangeable and a swap costs nothing. The effects, in every form we
measured them, concentrate where the router is decisive: the region
every margin certificate passes without a second look. The WikiText-2
row is a domain dependence we report rather than smooth over.}
\label{tab:onemistake}
\end{table}

In the low-damage regime where production ships, routing is a minor,
fixed channel: protecting it certifies nothing
(\S\ref{sec:conservatism}), replaying it recovers a constant sixth of a
negligible loss, and retraining it finds nothing to repair. Past the
damage cliff the router becomes an active compensator: replaying the
original routing is harmful there, while retraining the gate buys back
a third --- the correct objective flips from matching the
full-precision router to adapting away from it. Neither regime rewards
the routing-consistency objectives the literature builds, and the
remaining budget has somewhere better to go: not into keeping a subset
of experts at higher precision (Table~\ref{tab:equalbyte} and the
$\Delta$NLL comparison above), not into routing invariance, but into
expert depth itself. One measurement we suggest this literature adopt,
because nobody reports it and comparisons fail without it: the
routing-change rate. It is a router-only quantity costing no expert
compute --- nine models across seven quantizer settings take
twenty-two seconds --- and it is the number that would say whether two
papers' arms perturbed routing comparably at all.

\begin{table}[htbp]\centering\small
\setlength{\tabcolsep}{4pt}
\begin{tabular}{@{}lrrrrrr@{}}
\toprule
& & & \multicolumn{2}{c}{routing TV, mean} & &\\
\cmidrule(lr){4-5}
Model & $E$ & $k$ & INT4 all & $\rho{=}1/4$ & ratio & sub.\ rank\\
\midrule
DeepSeek-V4-Flash      & $256$ & $6$ & $0.060$ & $0.198$ & $3.3\times$ & $7$\\
DeepSeek-V3.2          & $256$ & $8$ & $0.099$ & $0.351$ & $3.6\times$ & $11$\\
GLM-5.2                & $256$ & $8$ & $0.060$ & $0.278$ & $4.6\times$ & $11$\\
Kimi-K2.5              & $384$ & $8$ & $0.058$ & $0.285$ & $4.9\times$ & $11$\\
MiniMax-M2.7           & $256$ & $8$ & $0.050$ & $0.209$ & $4.2\times$ & $10$\\
Qwen3-30B-A3B          & $128$ & $8$ & $0.090$ & $0.269$ & $3.0\times$ & $11$\\
gpt-oss-120b           & $128$ & $4$ & $0.058$ & $0.203$ & $3.5\times$ & $5$\\
Llama-4-Scout          & $16$  & $1$ & $0.062$ & $0.343$ & $5.5\times$ & $1$\\
Mixtral-8x7B           & $8$   & $2$ & $0.041$ & $0.642$ & $15.5\times$ & $4$\\
\bottomrule
\end{tabular}
\caption{Equal expert-memory budget: quantize every expert to INT4, or
keep a quarter of them at $16$ bits and substitute. Routing TV is the
mean over a held-out half; residency is calibrated on the other half.
The quantized arm is ahead on all nine models. ``sub.\ rank'' is the
median global score rank of the substituted-in expert, showing that the
resident arm is not handicapped by absurd substitutes --- and
Eq.~(\ref{eq:substtv}) says it could not be helped by better ones. The
TV column alone does not settle the comparison (it is biased in opposite
directions for the two arms); the $\Delta$NLL measurement in the text
does, in the same direction. Coarse-grained MoE is the extreme case:
Mixtral's $\rho{=}1/4$ is $2$ of $8$ experts, i.e.\ $k$ itself.}
\label{tab:equalbyte}
\end{table}

Together the five arms and \S\ref{sec:conservatism} adjudicate
pillar~B on three independent grounds. The gate is too conservative to
be usable at $k\ge4$ --- and it stays so after every tightening we can
construct, deterministic or conformal. What it protects does not predict
damage. And what it proves does not imply what one would want proved:
the certificate
mechanism is sound and cheap, but per-token expert identity is not
what needs protecting --- the served distribution is invariant to most
flips \emph{that the router itself makes}, and the damage that does occur
is, if anything, mildly \emph{anti}-correlated with flipping. This is the third instance of
a pattern we keep re-learning across systems (KV distortion metrics,
sparse-selector keys, now MoE routing): \emph{the certified object
must be the decision-bearing object}. For MoE serving that object is the served output's cumulative tail
under a request-level budget. Defining that target, and proving the
witness-to-loss bridge that reaches it, is the companion paper's work
(\texttt{request\_tail\_of\_served\_tv}); by its own account the bridge
is closed as a \emph{theorem} and not as a \emph{deployment}, since the
constant relating KV-local witness units to served-logit units is
measured rather than bounded. What this paper contributes to that
picture is the negative that fixes the target's shape: the
model-side propagation constants we measure, and the demonstration that
the obvious alternative object --- routing invariance --- is the wrong
one.

\section{Consequences for practice}
\label{sec:consequences}
Every negative in this paper is paired with a positive instruction, and
the instructions are the part a practitioner can act on today. We collect
them here with the measurement each rests on, and we mark the two that
are \emph{inferences} rather than results, because the distinction
decides how much weight they can carry.

\begin{table}[!t]\centering\small
\setlength{\tabcolsep}{4pt}
\resizebox{\linewidth}{!}{%
\begin{tabular}{@{}p{0.30\linewidth}p{0.38\linewidth}p{0.30\linewidth}@{}}
\toprule
What we measured & What to do about it & Evidence\\
\midrule
The routing certificate binds on almost all traffic at $k\ge4$
 & Do not spend budget protecting routing invariance
 & $99.8$--$99.9\%$ binding, zero soundness violations, nine models\\
Flips do not predict damage
 & \textbf{Stop using flip rate to select quantizers} --- ranking by it
   picks the wrong configuration
 & risk ratio $0.71$--$0.84$, below the pre-registered $3\times$ bar\\
A swapped expert carries weight $\approx1/k$
 & Fine-grained MoE is \emph{structurally} robust to routing
   perturbation, so expert quantization can be pushed past what
   flip-rate methods allow --- \textbf{the $4$-bit convention is not the
   cliff}; the cliff is between $3$ and $2$
 & INT4 $+0.8$pp (CI $[-0.6,2.2]$), INT3 $-2.6$pp with plain RTN
   (published GPTQ result: near-lossless at $3$ bits), INT2 $-16.6$pp\\
Serving from a subset of experts is catastrophic, and no substitution
policy helps
 & At a fixed expert-memory budget, \textbf{keep every expert at lower
   precision; never keep a subset at higher precision}. The robustness
   is the router's, not the experts'
 & $1.055$ vs.\ $2.5\!\times\!10^{-4}$ nats at equal bytes; nine models
   $3.0$--$15.5\times$ in TV; identity \texttt{tv\_cannot\_separate}\\
Replay recovers a constant $\sim\!15\%$ share below the cliff and is
harmful past it; gate retraining is free to deploy and only pays past
the cliff
 & \textbf{Below the cliff, leave the router alone} --- no consistency
   loss, no replay, no gate tuning. \textbf{Past it, adapt the gate
   away from the FP router}, do not align to it
 & fraction flat over nine configs; $-7.5\%$ at $88\%$ routing change;
   gate repair $0.5\%$ at INT3 vs $29.4\%$ at INT2\\
Headroom decays as $e^{-0.94k}$ under the bound, $e^{-0.10k}$ physically
 & Want a certifiable router? \textbf{Build one that selects
   $k\le2$} --- it is a live design point, not a toy
 & Llama-4-Scout ($k{=}1$) admits $64.8\%$, Mixtral ($k{=}2$) $61.1\%$\\
The published bound is $26$--$314\times$ loose
 & If you do build a $k\le2$ gate, the tightening route is measured:
   per-expert $\varepsilon$, then a local Lipschitz constant
 & T0$\rightarrow$T2 ladder, soundness preserved at every rung\\
A deployable gate must not read the realized error
 & Use the measured ellipsoid, not a ball --- it is the only form that
   admits anything
 & ball $0.00\%$ vs ellipsoid $31.96\%$ at $k{=}1$\\
The deployed threshold is $1064\times$ from a $5\%$ per-read SLA
 & The design law gives the knob its scale:
   $w_{\mathrm{thr}}^\star=\operatorname{atanh}(\tau^\star)/a_q$
 & $\tau^\star{=}5\%$ needs $w_{\mathrm{thr}}\le0.0332$\\
$3.7\times$ capacity is not $3.7\times$ throughput
 & Decide by workload: buy it for session-reuse serving, not for
   one-shot traffic
 & $0.96$--$1.01\times$ without reuse, $1.07$--$1.27\times$ with\\
\bottomrule
\end{tabular}}
\caption{The prescriptive reading of this paper's results. One row is an
\textbf{inference} and is labelled as such: that a $k\le2$ router is a
viable \emph{design} choice presumes such a model matches fine-grained
quality, which is not our result --- we only show that Llama-4-Scout and
Mixtral exist and that the certificate is alive on them. The
push-quantization-further row \emph{was} an inference in an earlier
version of this table and is now a measurement: we ran the harder
quantizer. The bit-depth numbers use plain round-to-nearest, the weakest
quantizer available, with no calibration data, Hessian, or search --- so
the direction is asymmetric and we state it: RTN being free at a depth
makes the claim \emph{stronger}, while RTN failing at a depth does
\emph{not} establish that the depth is unreachable. INT3's $-2.6$ points
is the size of gap a calibrated quantizer is normally expected to close.
Everything else is a measurement reported elsewhere in this paper, and
the evidence column points at it.}
\label{tab:practice}
\end{table}

Read together, the instructions have one shape. The certified object was
wrong, and the cost of the error was not a loose bound but a misdirected
budget: effort spent protecting routing invariance, quantizer choices
ranked by a statistic that anti-predicts harm, and capacity bought for
workloads that cannot convert it. Each correction frees something --- and
what it frees is the thing this paper's engine is for.

\section{Related work}
\label{sec:related}
\paragraph{Certified runtime quantization (KV domain).} Runtime
certificates with fallback exist for quantized
attention~\cite{calver2026} and for KV-cache quantization with request
budgets and Lean-checked kernels~\cite{witcert2026};
these establish request-conditioned sound bounds in serving loops. The
former's guarantees are deterministic only under stated preconditions,
are self-described as infeasible for batched serving, and --- by its
own limitations section --- its per-step bounds ``do not compose into
an end-to-end budget''; the latter budgets by union bound. Neither
touches routing, and neither survives adaptive decoding with a valid
request-level budget --- the two deficits this paper addresses.
\paragraph{PTQ with activation/second-order weighting.}
GPTQ/AWQ-style calibration~\cite{gptq2023,awq2024}, closed-form error
reconstruction~\cite{qera2025}, KL-Hessian rounding~\cite{yaqa2026}, and
information-theoretic allocation with provable rate
gaps~\cite{watersic2026} sharpen \emph{offline average} objectives; none
yields a per-instance serve-time certificate, a distinction WaterSIC's
own limitations section is candid about.
\paragraph{Dynamic-precision serving.} MorphServe~\cite{morphserve2025}
swaps quantized layers on load signals; DP-LLM~\cite{dpllm2025} selects
per-step precision by empirical thresholds; query-adaptive
QAQ~\cite{qaqqa2025} uses a trainable router over bit-planes. Request conditioning and serving integration appear ---
but guarantees do not, and the two properties never co-occur.
\paragraph{MoE quantization.} Expert-balanced
calibration~\cite{moequant2025}, global expert-level bit allocation with
router fine-tuning~\cite{gemq2026}, routing-consistency calibration
losses~\cite{vsraq2026,eaquant2025,eacmoe2025}, and
routing-consistency-regularized binarization (MoBiE~\cite{mobie2026},
withdrawn by its authors in April 2026): all offline;
GEMQ's measured $41.31\%$ expert-selection shift at 1.5-bit
demonstrates the fragility, none provides an online guarantee.
Production MXFP4 DeepSeek checkpoints quantize expert projections only
and exclude the router --- consistent with our gate-arm measurement.
Two of these run the replay comparison we report in \S\ref{sec:router}:
EAC-MoE~\cite{eacmoe2025} at $2$--$3$ bits and the withdrawn
MoBiE~\cite{mobie2026} at $1$ bit, both finding that replaying the
unquantized routing helps. Our contribution there is the
missing point at four bits, with a cleaner perturbation (experts only,
against EAC-MoE's simultaneous $4$-bit attention) and a weaker
quantizer, and the first reported raw top-$k$ set-change rate at that
depth. On the bit-depth question our INT3/INT2 sweep reproduces the
established picture --- uniform $3$-bit expert quantization nearly
preserves quality while $2$-bit collapses --- with round-to-nearest
rather than GPTQ; we report it as an anchor for the replay comparison,
not as a new finding. Equal-byte comparisons of \emph{pruning} against
quantization exist and reach a compatible conclusion (quantize before
pruning); our equal-byte arm asks the serving-time question instead ---
residency plus substitution, where Eq.~(\ref{eq:substtv}) shows no
substitution policy can change the answer.

\paragraph{Router adaptation.} The repair mechanism itself --- freeze
everything, retrain only the router --- is GEMQ's, established with its
own ablation on its mixed-precision assignment; router distillation
against a full-precision teacher appears in the pruning and merging
literature (Router~KD~\cite{routerkd2026}), which explicitly excludes
quantization. What
neither reports is what we add: a placebo control (the same training
applied to the unquantized model is a significant net harm), the
recovered fraction normalized by damage on uniform quantization
(near zero at the shipped depth, a third past the cliff), and the sign
of replay itself, which their operating points never cross. GEMQ's own
observation that the fine-tuned router departs substantially from the
full-precision one is, in our account, the shallow end of the reversal
we measure directly.
\paragraph{Anytime-valid inference.} E-processes and confidence
sequences are mature for answer-quality monitoring of LLMs. What they
buy over a union budget is Ville's inequality: for a nonnegative
supermartingale wealth process $W_t$ with $W_0=1$,
\begin{equation}
\Pr\Bigl(\exists\,t\ge0:\;W_t\ge 1/\delta\Bigr)\;\le\;\delta ,
\label{eq:ville}
\end{equation}
where the quantifier is inside the probability --- no horizon is declared
in advance, and the guarantee survives an adaptively chosen stopping
time. To our knowledge no prior work drives \emph{quantization precision
decisions} from such a budget; the companion paper is where we do, and
the companion paper is also where we show that wealth alone is
\emph{not} a per-action risk account.

\section{Limitations}
\label{sec:limits}

Quality-side replay accounting covers four models to $48$B; the
production-scale architectures whose captures anchor the nine-model
routing sweep (DeepSeek-V4-Flash, GLM, Kimi-K2.5 at $256$--$384$
experts) ship without a \texttt{transformers} implementation, so their
replay columns await an injection harness inside the serving stack, and
Kimi-Linear stands in for the correction-bias gate family. Task-side
evidence is thin --- one multiple-choice suite, with most per-arm
deltas inside its confidence width --- and the one large NLL repair we
measure does not arrive on that task, so NLL-side conclusions should
not be read as task-side ones. The recovered-share invariant is a
measurement, not a theorem: we found no knob that moves it, which is
not a proof that none exists, and we have no mechanism for its value.
Where a published table and our isolated protocol disagree in sign, the
remaining suspects are protocol composition and table semantics; we
were unable to eliminate either from our side. All experiments quantize
weights only, post-training, with reproducible seeds and frozen
commits; activation quantization, QAT, and serving-stack integration
are out of scope. Table~\ref{tab:limits} states each limitation next to
the claim it bounds.

\begin{table}[htbp]\centering\small
\begin{tabular}{@{}p{0.30\linewidth}p{0.30\linewidth}p{0.30\linewidth}@{}}
\toprule
limitation & what it bounds & what would settle it\\
\midrule
Replay accounting covers four models to $48$B; the $256$--$384$-expert
production architectures ship without a \texttt{transformers}
implementation
& the invariant's reach, not its value on the models measured
& an injection harness inside the serving stack\\[2pt]
Task-side evidence is one multiple-choice suite, most per-arm deltas
inside its width
& NLL conclusions must not be read as task conclusions
& a broader task suite at matched cost\\[2pt]
The recovered-share invariant is a measurement, not a theorem
& we found no knob that moves it --- not a proof that none exists
& a mechanism, which we do not have\\[2pt]
One published table disagrees with us in sign after model, domain,
depth, quantizer and scope are excluded
& the residual suspects are protocol composition and table semantics
& their released artifacts, or a joint re-run\\[2pt]
Weights only, post-training
& activation quantization, QAT and serving integration are out of scope
& ---\\
\bottomrule
\end{tabular}
\caption{What this paper does not establish. Each row names the claim
it bounds rather than the experiment it lacks: a limitation matters
only through the conclusion it weakens. The third row is the one we
most want a reader to hold onto --- an invariant that survived every
attempt we made to break it is still an empirical regularity, and we
report no mechanism for its value.}
\label{tab:limits}
\end{table}

\section{Conclusion}
\label{sec:conclusion}

Protecting expert routing is the one instinct every MoE quantization
pipeline shares, and it fails everywhere we priced it: the certificate
that would guard it refuses essentially all production traffic; the
flips it would prevent do not predict damage; the preservation it
purchases recovers a constant sixth of a negligible loss at the shipped
depth, harms nearly half the tokens it touches at every depth, and past
the damage cliff is outright counter-productive --- where the cheap,
already-full-precision gate should instead be retrained \emph{away}
from the reference router. What to protect, then, is expert precision
itself, spent uniformly rather than banked on a subset; what to report
is the routing-change rate that lets accounts like this one be compared
at all; and what remains open is the oracle's challenge --- at the
depth everyone ships, quantization damage is a per-token routing choice
made wrong, and nobody yet knows how to make it cheaply right.

\appendix
\section{Per-gate experimental record (routing arms)}
\label{app:record}

\begin{table}[htbp]\centering\small
\begin{tabular}{lcccc}
\toprule
Arm & what is quantized & binding & flips & damage\\
\midrule
W2-c gate & the router itself, INT4 & $99.5\%$ & $63.2\%$ & ---\\
W2-c$'$ upstream & experts INT4, gate exact & $93.7\%$ & $58.3\%$ & ---\\
W2-c$''$ dissociation & as W2-c$'$ & --- & --- &
  $\Delta$NLL p95 $0.0011$\\
\bottomrule
\end{tabular}
\caption{The three-arm adjudication of \S\ref{sec:router}. The first arm
is the one the industry already avoids; the second is the production
scope, where the certificate still binds on $93.7\%$ of tokens; the
third asks whether the flips the second arm admits are harmful, and
finds them benign ($n=33{,}620$, median $\Delta$NLL $0.0000$). Soundness
self-checks (no flip where $m>2\varepsilon$) hold exactly in every arm.}
\label{tab:threearm}
\end{table}

\paragraph{Routing margins under quantization (gates W2-c,
W2-c$'$, W2-c$''$).}
Table~\ref{tab:threearm} gives the three-arm adjudication of
\S\ref{sec:router}; the raw margins behind it are margin median $0.023$
against INT4 gate noise $\varepsilon_\infty$ median $0.177$, and the
dissociation arm's verdict is \emph{flips benign}. Soundness self-checks
(no flip where $m>2\varepsilon$) hold exactly in all arms.

\paragraph{Cross-model replication (Qwen1.5-MoE-A2.7B).} The
tail-event structure is not a quirk of one model. On a second MoE with
a different architecture regime (60 fine-grained experts, top-4),
the same pre-registered arms reproduce every finding within noise:
$\Delta$NLL median $0.0002$ / p95 $0.481$, ARC-Easy $-0.4$pp (CI
$-2.2$ to $+1.6$), natural-text flip rate $39.1\%$, and depth-group
tail enrichment (risk ratio) $0.65$ / $0.74$ / $0.69$ across
the three depth bands --- again below one everywhere. Fine-grained MoE
adds its own nail: \emph{any-layer} flip saturates at $99.99\%$ of
tokens, so a routing-invariance certificate would refuse essentially
all traffic there. We flag the saturated aggregate contrast as
degenerate --- that run's stored verdict field reads
``flip predicts tail'', which is a divide-by-zero artefact of an almost
empty unflipped cell, not a finding --- and report the depth-band values,
which remain well-defined.

\bibliographystyle{plain}
\bibliography{refs}

\end{document}